\documentclass[trackchanges,resetfootnote]{aastex701}
\usepackage[horizontal=false,skipempty=true]{credits}

\bibpunct[:]{(}{)}{,}{a}{}{,}
\usepackage{graphicx}	
\usepackage{amsmath}	
\usepackage{amssymb}	
\usepackage{comment}    
\usepackage{bm}
\usepackage{color}
\usepackage{CJKutf8}    
\usepackage{url}
\usepackage{caption}

\begin{document}

\title{E(2)-Equivariant Steerable Convolutional Neural Network for Black Hole Spin and Inclination Angle Prediction}

\author[0009-0004-7975-9796]{Mikiya M. Takahashi}
\affiliation{National Institute of Technology, Tokyo College, 1220-2, Kunugida-machi, Hachioji, Tokyo, 193-0997, Japan}
\email{m\_takahashi@tokyo-ct.ac.jp}

\author[0000-0003-3640-1749]{Yuta Asahina}
\affiliation{Center for Computational Sciences, University of Tsukuba, 1-1-1, Ten-nodai, Tsukuba, Ibaraki, 305-8577,
Japan}
\email{asahinyt@ccs.tsukuba.ac.jp}

\author[0000-0002-2309-3639]{Ken Ohsuga}
\affiliation{Center for Computational Sciences, University of Tsukuba, 1-1-1, Ten-nodai, Tsukuba, Ibaraki, 305-8577,
Japan}
\email{ohsuga@ccs.tsukuba.ac.jp}

\author[0000-0002-3110-5732]{Rohta Takahashi}
\affiliation{National Institute of Technology, Tomakomai College, 443, Nishikioka, Tomakomai, Hokkaido, 059-1275, Japan}
\email{takahashi@tomakomai-ct.ac.jp}

\author[]{Masayuki Umemura}
\affiliation{Center for Computational Sciences, University of Tsukuba, 1-1-1, Ten-nodai, Tsukuba, Ibaraki, 305-8577,
Japan}
\email{umemura@ccs.tsukuba.ac.jp}

\author[]{Takumi Ogawa}
\affiliation{National Institute of Technology, Ibaraki College, 866, Nakane, Hitachinaka, Ibaraki, 312-8508, Japan}
\email{togawa@ibaraki-ct.ac.jp}

\begin{abstract} 

To estimate the black hole (BH) spin and the inclination angle from images, we construct a neural network based on the E(2)-Equivariant Steerable Convolutional Neural Network (CNN) architecture. We generate approximately $10^4$ images using a semi-analytic model, and we train the network. As a result, for the validation data, we successfully developed a neural network capable of recovering the BH spin and the inclination angle.
Specifically, the standard deviations of the prediction errors between the true and predicted values are approximately $0.03$ for the dimensionless spin parameter and $1.62^\circ$ for the inclination angle, respectively. In addition, our analysis of the thin ring-like images suggests that the direct emission from the accretion disk is important to estimate the inclination angle, and the higher-order emission is important for predicting the spin parameter.
We further assume the Black Hole Explorer observations and investigate the performance for the blurred images. In this case, it is found that the BH spin and inclination angle of rapidly spinning BHs whose dimensionless spin parameter is greater than $0.5$ can be recovered with particularly high accuracy. The standard deviation of the prediction error between the true and predicted values of the dimensionless spin parameter is approximately $0.03$ for the blurred images. 
Finally, we also investigate the performance for the images of accretion disks with a finite scale height. We find that the prediction errors between the true and estimated values are $\lesssim 0.4$ for the dimensionless spin parameter, and $\lesssim 20^\circ$ for the inclination angle. 
Our results demonstrate the feasibility of independently estimating the BH spin and inclination angle from images obtained by high-resolution observations, such as those expected from the Black Hole Explorer.

\end{abstract}




\section{Introduction} \label{sec:intro}

In April 2019, the Event Horizon Telescope (EHT) Collaboration released the first image of a supermassive black hole (BH) at the center of M87 \citep{EHT1, EHT2, EHT3, EHT4, EHT5, EHT6}. The image is believed to include the BH shadow predicted by general relativity and the photon ring, which is the bright thin ring formed by photons orbiting around the BH. The geometric features (i.e., size, shape) of the BH shadow are mainly determined by the BH mass, BH spin, and the inclination angle \citep{Bardeen1973, Teo2003, Takahashi2004}. Thus, the BH shadow is an important observational feature for investigating the space-time structure, including the BH spin.

Constraining the BH spin, however, has not been successful. Specifically, comparisons of the observed image of M87* with simulated images from general relativistic magnetohydrodynamics (GRMHD) and general relativistic radiative transfer (GRRT) simulations indicate that the angular momentum of the BH is nonzero and that the angular momentum vector of the BH is oriented away from Earth \citep{EHT1}. This limitation arises because the angular resolution of the EHT is insufficient to detect the dependence of the geometric features of the BH shadow on the BH spin and the inclination angle. In order to achieve the high-resolution observations sufficient to constrain the BH spin, a space very-long-baseline interferometry (VLBI) mission, the Black Hole Explorer (BHEX), is being planned \citep{EHE_whitepaper, BHEX_SPIE1, BHEX_SPIE_Japan}. The angular resolution of BHEX is approximately three times better than that of the EHT. With BHEX, it is expected that the photon ring will be clearly observed and the BH spin will be strongly constrained \citep{Lupsasca2024b}. 

Theoretical studies regarding the estimation of the BH spin from images, including the photon ring, have been actively conducted. Studies focusing on how the size and shape of the photon ring, which BHEX is expected to observe, depend on the BH spin suggest that the BH spin and the inclination angle can be independently determined with various methods \citep{Farah2020, Gralla2020a, Gralla2020b, Gralla2020c, Broderick2022, Paugnat2022}. In \citet{Kawashima2021, Ogihara2024}, it was suggested that the BH spin can be constrained by the ring-like images generated by the emission from the separation surface, which is the boundary of the inflow and outflow in the jet. In \citet{Kawashima2019} and \citet{Chael2021}, a method that combines the photon ring with the image created by the emission from the innermost region of the accretion flow was proposed for estimating the BH spin. Furthermore, the BH spin may potentially be constrained by the time variability of the images obtained by high-frequency observations \citep[][]{Moriyama2017, Moriyama2019, Tiede2020, Wong2021, Wong2024, Takahashi2026}. However, when GRMHD and GRRT simulations, whose computational cost is very high, are used, it is not easy to survey the wide parameter ranges of the BH spin, inclination angle, and the accretion flow structure. 

Recently, machine-learning methods have been highlighted as one of the ways to recover the BH parameters from the images \citep{vanderGucht2020, Qiu2023, Farah2024, EHTML1, EHTML2, EHTML3, Lai2025, Lai2026}. Convolutional Neural Networks (CNNs), which are commonly used in image analysis, have been applied for this purpose by \citet{vanderGucht2020}. In that work, they tried to recover the BH spin, inclination angle, BH mass, mass accretion rate, temperature of the accretion flow, and the position angle, which is the orientation angle of the angular momentum vector of the BH projected onto the screen, from simulated images based on GRMHD and GRRT simulations. They concluded that some parameters can be estimated from the images obtained by observations with an angular resolution equivalent to that of the EHT. In \citet{Qiu2023, Farah2024}, a method based on a decision tree is used. In \citet{Qiu2023}, they focused on the polarization signatures of images and tried to estimate the BH spin, inclination angle, temperature of the accretion flow, and the magnetic field polarity. They reported that the parameters, excluding the magnetic field polarity, can be estimated. In \citet{Farah2024}, they focused on the ``geometric measurable'' of the photon ring obtained by semi-analytic simulations \citep{Palumbo2022} and tried to recover the BH spin and the inclination angle. As a result, after retraining, they found that the BH spin can be estimated from the images with an angular resolution equivalent to that of BHEX. However, in \citet{vanderGucht2020, Qiu2023}, they use images based on the GRMHD simulations, and the computational cost to prepare the dataset is very high. In \citet{Qiu2023, Farah2024}, it is necessary to choose the input features manually because they used models based on decision trees. In these situations, the conclusion may depend on the choice of the features. In addition, it is not certain whether these methods are applicable to realistic images.

In this work, in order to recover the  BH spin and the inclination angle from the images accurately, we construct a neural network that can be applied to the images obtained by future observations, such as BHEX. We use the equatorial emission model used in \citet{Gralla2020c, Chael2021} to reduce the computational cost of preparing the dataset. Furthermore, we apply, for the first time, the E(2)-Equivariant Steerable CNN \citep{Weiler2018, Weiler2019, Weiler2021} to BH images to develop a network with improved rotational robustness. In Section \ref{sec:method}, we introduce the equatorial emission model and the network architecture. In Section \ref{sec:result}, we show the performance for the validation data and the blurred images assuming the BHEX. In Section \ref{sec:summary}, we summarize the discussions and conclusions. We use the units $c=G=1$.

\section{Methods} \label{sec:method}

\subsection{Equatorial emission model} \label{subsec:model}
Our datasets are generated using the semi-analytic model from \citet{Gralla2020c, Chael2021}. In this model, the intensity at a point $(X,Y)$ on the observer's screen, $I(X,Y)$, is given by
\begin{align}
    I(X,Y) = \sum_{n} f_n j(r_n) g^3,
\end{align}
where $n$ is the number of times that the photon reaching $(X,Y)$ crosses the equatorial plane, $r_n$ is the distance from the BH at the point that the photon intersects the equatorial plane for the $(n+1)$th time, and $f_n$ is a free parameter. We set $f_0=1, f_n=2/3$ (for $n>0$) in this work.

The emissivity at a distance $r$ from the BH is denoted by $j(r)$. In this model, the emissivity $j(r)$ is assumed to be concentrated in the equatorial plane and given by
\begin{align}
    \log [j(r)] = p_1 \log \left( \frac{r}{r_+} \right) + p_2 \left[ \log \left( \frac{r}{r_+} \right) \right]^2, \label{eq:logj}
\end{align}
where $r_+$ is the event horizon radius, which is a function of the dimensionless spin parameter of the BH, $a$. Additionally, $p_1$ and $p_2$ are free parameters and set to be $p_1=-2$ and $p_2 = -1/2$, respectively.

The redshift factor $g$ is determined by the fluid four velocity $u_\mu$ and the Kerr metric. The fluid four velocity $u_\mu$ is set to reproduce the recent results of the GRMHD simulations of the magnetically arrested disk (e.g., \citet{Narayan2022}) as
\begin{align}
    \frac{u_r}{u_t} &= -V_{\rm ISCO} \left( \frac{r}{r_{\rm ISCO}} \right)^{q_1} \left[ \frac{1}{2} + \frac{1}{2} \left( \frac{r}{r_{\rm ISCO}} \right)^{\frac{1}{\delta}} \right]^{\delta (q_2-q_1)}, \label{eq:ur} \\
    \frac{u_\phi}{u_t} &= l_{\rm ISCO} \left( \frac{r}{r_{\rm ISCO}} \right)^{\frac{1}{2}}. \label{eq:uphi}
\end{align}
Here, $r_{\rm ISCO}$ is the radius of the Innermost Stable Circular Orbit (ISCO), and we set $l_{\rm ISCO}=1, V_{\rm ISCO}=2, q_1=-6, q_2=-2, \delta = 1/5$. 
In this paper, $r_{\rm ISCO}$ is fixed to the value for the dimensionless spin parameter $a=0.9375$.
The time component of the fluid four velocity $u_t$ is calculated by assuming $u_{\theta}=0$ and using the normalization condition of the four velocity $u^\mu u_\mu = -1$. In this work, $n$, $r_n$, and $g$ are computed by a part of the ray-tracing GRRT code: \texttt{CARTOON} \citep{Takahashi2022}. We note that all free parameters in this model are set by referencing \citet{Chael2021}.

Other parameters to calculate $I(X,Y)$ are as follows. The BH mass, $M_{\rm BH}$, and the distance between the BH and the observer, $D$, are $M_{\rm BH}=6.5\times10^9 M_\odot$ and $D=16.7$ Mpc. The size of the screen is $-10 r_{\rm g} \leq X \leq 10r_{\rm g},-10 r_{\rm g} \leq Y \leq 10r_{\rm g}$ ($r_{\rm g}$ is the gravitational radius), and the screen is equally divided into $512 \times 512$ pixels. 

\begin{figure}[]
      \centering
        \includegraphics[width=0.5\columnwidth]{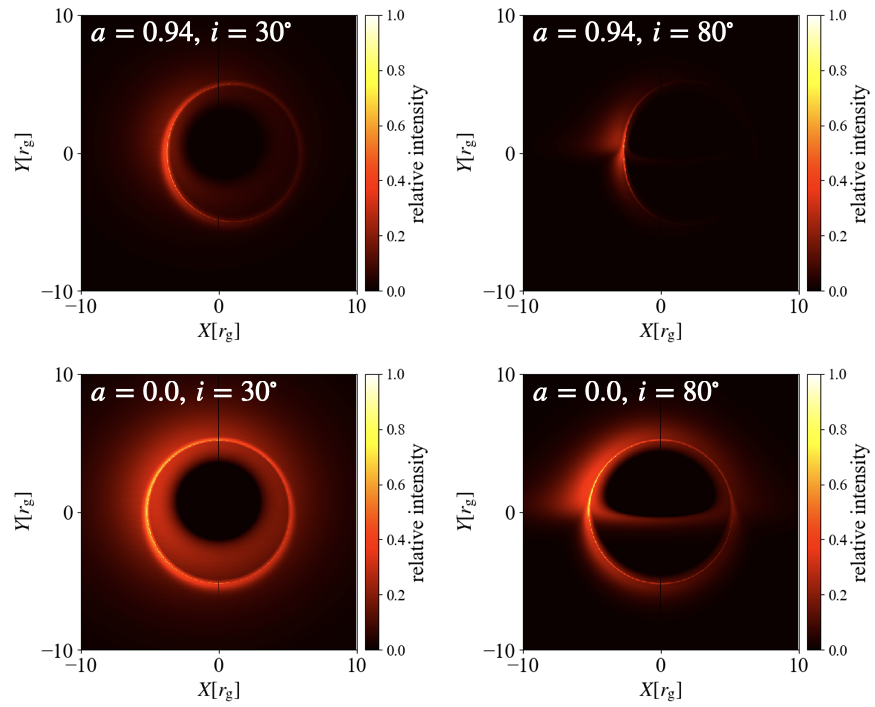}
         \caption{Example images based on \citet{Gralla2020c, Chael2021} in the case of $a=0.94,\ i=30^\circ$ (top left), $a=0.94,\ i=80^\circ$ (top right), $a=0.0,\ i=30^\circ$ (bottom left), and $a=0.0,\ i=80^\circ$ (bottom right), respectively. The intensity in this figure is rescaled in the range of $0\leq I(X,Y) \leq1$.}
         \label{fig:example}
\end{figure}

Figure \ref{fig:example} shows example images generated by the equatorial emission model.
The image consists of two structures. One is the photon ring (called the $n\geq1$ subring), which is created by the photons that cross the equatorial plane more than once. The other is the dimly spread structure (called the $n=0$ subring), which is generated by the photons that cross the equatorial plane at most once.

\subsection{Dataset} \label{subsec:dataset}
The structure of generated images depends only on the dimensionless spin parameter $a$ and the inclination angle $i$ when the BH mass is fixed. In this research, we vary the spin parameter in intervals of 0.01 within the range $0 \leq a \leq 0.99$, and the inclination angle in intervals of $1^\circ$ within the range $0^\circ \leq i \leq 89^\circ$, and generate approximately $10^4$ images in total.

Before learning, we perform image preprocessing. First, we rescale the intensity $I(X,Y)$ to be in the range of $0\leq I(X,Y) \leq1$ by dividing by the maximum intensity in the image. Then, 75\% of the randomly selected images are used as the training dataset and 25\% as the validation dataset. During training and validation, data augmentation is performed using random rotations from $0^\circ$ to $360^\circ$ \footnote{In this case, the size of the dataset does not increase.}.

By using the dataset generated in this work, a generalizable neural network is expected to be realized. There are two reasons for this. First, compared to previous studies, the range of the spin parameter and the inclination angle in the dataset is very wide. In \citet{vanderGucht2020}, the simulated images based on the GRMHD simulations, whose computational cost is high, are used as the training dataset. Thus, the number of spin values in the dataset is only five. Furthermore, they estimated the spin parameter as a classification task, and their network may not generalize well to unseen images. Second, we semi-analytically generate the physically motivated dataset using the model in \citet{Gralla2020c, Chael2021}. In \citet{Farah2024}, although the size of the dataset is large ($\simeq 10^6$), they use simple images (focusing only on the $n=1$ subring) as a training dataset. In addition, the input features must be manually chosen in their algorithm. Depending on the choice of geometric features of the $n=1$ subring, the results could change. 
In this work, we generate both the direct emission (the $n=0$ subring) and the higher-order emission (the $n\geq 1$ subring), and employ a CNN that can automatically extract features from the images.

\subsection{Network architecture} \label{subsec:network}
An equivariant neural network is a neural network in which the properties of the intermediate space remain unchanged under a given symmetry group action. 
In this study, we construct the regression network based on the E(2)-Equivariant Steerable CNN, which preserves the equivariance of the intermediate features under the rotation of input images \citep{Weiler2019, Cesa2022} using the \texttt{e2cnn} extension to the PyTorch library\footnote{\url{https://github.com/QUVA-Lab/e2cnn}} \citep{Weiler2019}.
In the context of astrophysics, the E(2)-Equivariant Steerable CNN was used for the classification of radio galaxies \citep{Scaife2021}. A detailed framework for Steerable CNNs is presented in \citet{Cohen2016, Weiler2018, Weiler2019, Weiler2021}.

\begin{figure}[]
    \centering
        \includegraphics[width=0.5\columnwidth]{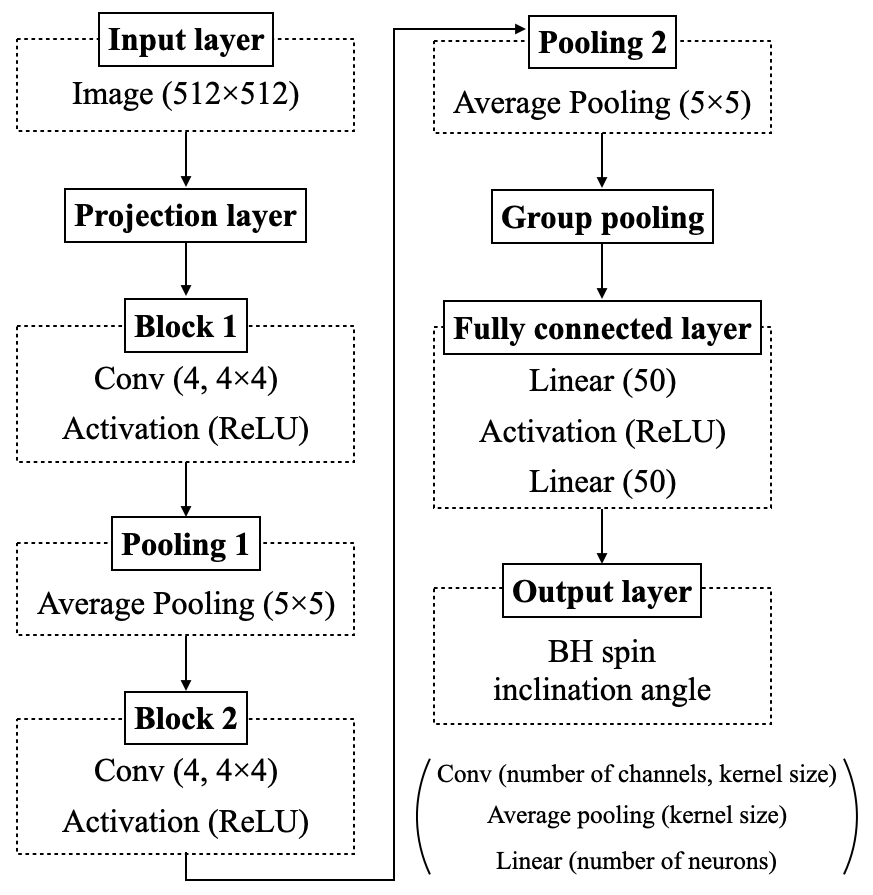}
         \caption{Architecture of the E(2)-Equivariant Steerable CNN used in this work.}
         \label{fig:model}
\end{figure}

The network architecture in this work is shown in Figure \ref{fig:model}, and the hyperparameters are shown in Table \ref{tab:hypara}.
The time required for one training session is approximately five hours using an NVIDIA A100 GPU with the hyperparameters shown in Table \ref{tab:hypara}.

\begin{table}
 \begin{center}
 \caption{List of hyperparameters}
 \label{tab:hypara}
 \begin{tabular}{cc}
  \hline
  loss function & Mean Squared Error \\
  optimizer & Adam \\
  learning rate & $10^{-4}$ \\
  weight decay & $10^{-5}$ \\
  batch size & 50 \\
  epochs & 200 \\
  \hline
 \end{tabular}
 \end{center}
\end{table}
The difference between the E(2)-Equivariant Steerable CNN and the conventional CNN is whether a symmetry group action is applied or not. In Figure \ref{fig:model}, the symmetry group actions are performed in the Projection layer and Group pooling. The intermediate layers in the E(2)-Equivariant Steerable CNN are spread not only in the spatial direction but also in the group direction. The input images are first lifted to the cyclic group ${\rm C}_{N_\theta}$ of order $N_\theta$ (from the Input layer to the Projection layer). Convolutions similar to those in conventional CNNs are performed for each group (from Block 1 to Pooling 2). Then, the equivariant features for the rotation of the input images are obtained from the feature maps spread in the group direction (Group pooling). Finally, the network outputs the spin parameter and the inclination angle (from Fully connected layer to Output layer). In this way, a network can be constructed that satisfies the invariance of the output values for discrete rotational transformations. In this paper, we set $N_\theta=8$, and use eight filters rotated every $360^\circ / N_\theta = 45^\circ$.

\section{Results} \label{sec:result}
\subsection{Performance on validation data} \label{subsec:validation}

\begin{figure*}[]
    \centering
        \includegraphics[width=\linewidth]{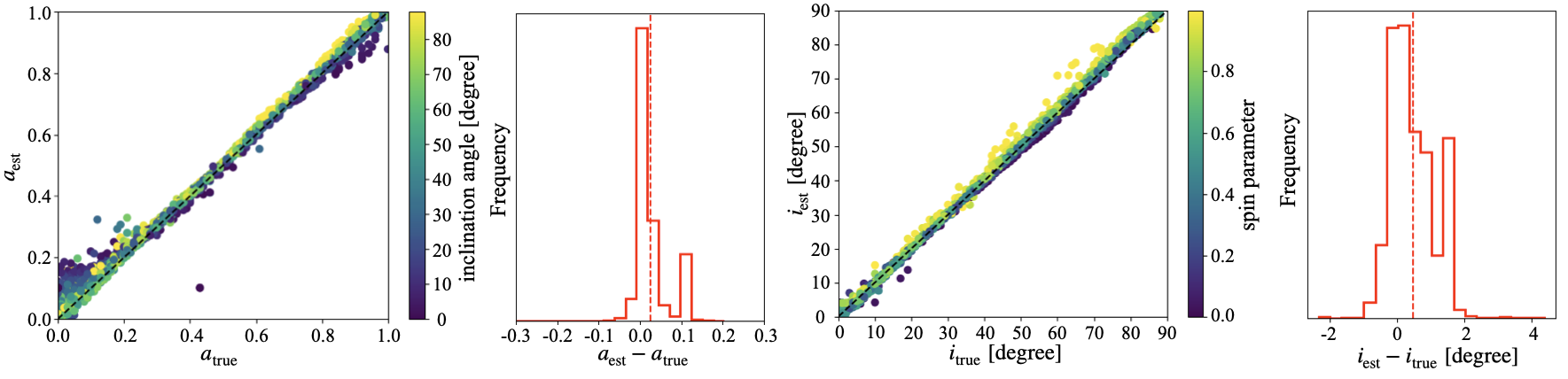}
         \caption{Performance on the validation data. From left to right, we show the estimated and true values of the spin parameter (the color of each point denotes the inclination angle of each image), the histogram of the prediction error of the spin parameter, the estimated and true values of the inclination angle (the color of each point denotes the spin parameter of each image), and the prediction error of the inclination angle.  Subscripts ``true'' and ``est'' mean the true value and estimated value, respectively. In each histogram, the vertical dotted line represents the mean absolute error.}
         \label{fig:result_val}
\end{figure*}

Figure \ref{fig:result_val} shows the performance on the validation data. Hereafter, we show the averaged results over five training runs with different weight initializations. 
Regarding the spin parameter, the standard deviation of the prediction error is approximately 0.03. As for the inclination angle, the standard deviation of the prediction error is approximately $1.62^\circ$. These results demonstrate that our network can accurately predict the spin parameter and the inclination angle, independently. The robustness of the prediction against the random division of the dataset was confirmed using four-fold cross-validation. The model accuracy tends to worsen when the number of layers increases.

We note that comparisons between our study and previous works should not be interpreted as strong evidence that one model outperforms another, because the training datasets, input-image structures, model architectures, target parameters, and evaluation protocols differ among the studies. A controlled benchmark using a common dataset and an identical evaluation protocol is required to establish the relative performance of these methods.

We can investigate which parts of the input images are important for predicting the spin parameter and the inclination angle by analyzing the saliency maps \citep{Simonyan2013}. A saliency map is generated by calculating the gradient of the output with respect to the input image. The saliency map highlights the pixels that are more important for the output. 

\begin{figure*}[]
    \centering
        \includegraphics[width=0.6\linewidth]{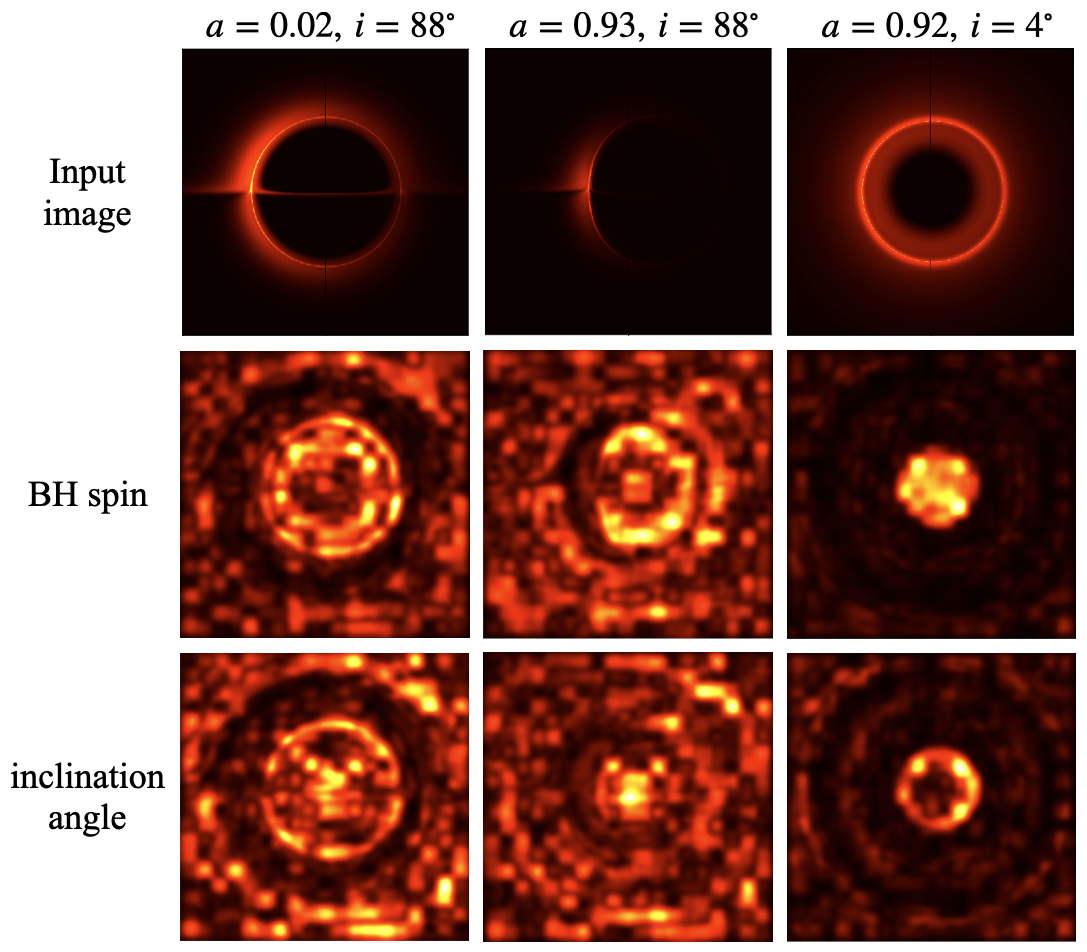}
         \caption{Input images (top row), saliency maps regarding the spin parameter (middle row), and the inclination angle (bottom row). From left to right, we show the case of $a=0.02, i=88^\circ$, $a=0.93, i=88^\circ$, and $a=0.92, i=4^\circ$. All panels share the same spatial scale.}
         \label{fig:saliencymap}
\end{figure*}

Figure \ref{fig:saliencymap} shows the input images (top row), the saliency maps for the spin parameter (middle row), and those for the inclination angle (bottom row).
Yellow to red pixels in Figure \ref{fig:saliencymap} represent regions of high importance for the prediction of the spin parameter and the inclination angle. In particular, in the edge-on case, the pixels around the $n\geq1$ subring are particularly important for estimating the spin parameter (see left and middle panels in the middle row). The photons that reach inside the $n\geq1$ subring are emitted from the accretion flow in front of the BH, as seen from the screen. These components are produced by the photons that are not strongly affected by light bending and travel nearly along the observer’s line of sight. Therefore, these components tend to depend on the inclination angle. By comparing the left and middle columns, we can see that this trend is common, regardless of the magnitude of the spin parameter. 

On the other hand, in the case of a small inclination angle (see right column), pixels corresponding to the interior of the lensed horizon are more important than the pixels around the $n\geq1$ subring for predicting both the spin parameter and the inclination angle. We find that the geometric features of the $n\geq1$ subring do not seem to be important for predicting the spin parameter and the inclination angle in the face-on case.

Figure \ref{fig:saliencymap} suggests that not only the geometric structure of the $n\geq1$ subring, but also that of the lensed horizon, plays an important role in estimating the spin parameter and the inclination angle with neural networks. In addition, it is also implied that the spin parameter and the inclination angle can be predicted accurately in the parameter range with a larger spin parameter and higher inclination angle, where the structures near the $n\geq1$ subring and lensed horizon are clearly separated in the saliency map. This fact, furthermore, may imply that our network implicitly learns physically meaningful correlations.

\subsection{Comparison of E(2)-Equivariant Steerable CNN and conventional CNN} \label{subsec:comparison}
\begin{figure*}[]
    \centering
        \includegraphics[width=0.6\linewidth]{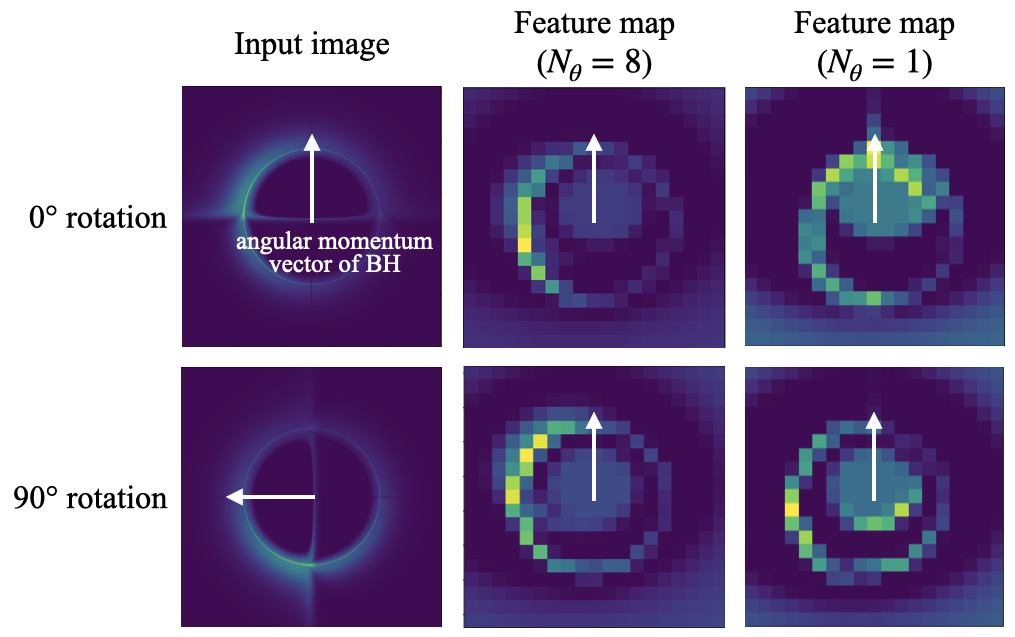}
         \caption{Resultant feature maps after Pooling 2. From left to right, we show the input images, feature maps in the case of the E(2)-Equivariant Steerable CNN ($N_\theta=8$), and feature maps of the conventional CNN ($N_\theta=1$). The top and bottom rows show the difference when the input image is rotated $90^\circ$. White arrows denote the projected direction of the angular momentum vector of the BH.}
         \label{fig:featuremap}
\end{figure*}

We can clearly see the difference between the E(2)-Equivariant Steerable CNN and the conventional CNN by investigating the intermediate feature maps. Figure \ref{fig:featuremap} shows example feature maps of the E(2)-Equivariant Steerable CNN (i.e., $N_\theta=8$) and the conventional CNN (i.e., $N_\theta=1$) after Pooling 2.
From the middle column, we can see that the structures of intermediate feature maps do not change much in the E(2)-Equivariant Steerable CNN when the input images are rotated. For instance, when we fix the direction of the BH's angular momentum vector to the top, the position of the maximum value in the feature map (yellow region) relative to the screen center is almost the same (see top middle and bottom middle panels). In contrast, it can be seen that the structures of feature maps change in the conventional CNN when the input images are rotated (see top right and bottom right panels). We can see that the E(2)-Equivariant Steerable CNN can extract the equivariant features even if the input images are rotated.

In order to evaluate the prediction performance quantitatively, we calculate two metrics. One is the mean squared error (MSE), which is given by
\begin{align}
    {\rm MSE} = \frac{1}{N_{\rm data}} \sum_{i} (y_{i,\rm est}-y_{i,\rm true})^2,
\end{align}
where $N_{\rm data}$, $y_{i,\rm est}$, and $y_{i,\rm true}$ represent the total number of data points, the prediction, and the true values. The smaller the MSE is, the smaller the error between the true and predicted values is, indicating a good model. The other metric is the coefficient of determination (${\rm R^2}$), which is given by
\begin{align}
    {\rm R^2} = 1 - \frac{\displaystyle \sum_{i} (y_{i,\rm true}-y_{i,\rm est})^2}{\displaystyle \sum_{i} (y_{i,\rm true}-\bar{y})^2},
\end{align}
where $\bar{y}$ is the average of the true values. The coefficient of determination ${\rm R^2}$ approaches 1 for a good model. When we compare the E(2)-Equivariant Steerable CNN and conventional CNN, the network architecture, hyperparameters, and datasets are identical, except for $N_\theta$.

The E(2)-Equivariant Steerable CNN can not only extract equivariant features, but also show higher performance. Table \ref{tab:1_vs_8} shows the MSEs and ${\rm R}^2$ values of the E(2)-Equivariant Steerable CNN and the conventional CNN.
\begin{table}
 \begin{center}
 \caption{Quantitative performance comparison between E(2)-Equivariant Steerable CNN and conventional CNN}
 \label{tab:1_vs_8}
 \begin{tabular}{c|cc}
  \hline
   & $N_\theta=8$ & $N_\theta=1$ \\
   \hline
  MSE (spin parameter) & $1.9\times 10^{-3}$ & $3.9\times 10^{-3}$\\
  MSE (inclination angle) & $4.2 \rm{\ deg^2}$ & $13.6\rm{\ deg^2}$\\
  ${\rm R^2}$ (spin parameter) & 0.98 & 0.96 \\
  ${\rm R^2}$ (inclination angle) & 0.99 & 0.98 \\
  \hline
 \end{tabular}
 \end{center}
\end{table}
The MSEs of the E(2)-Equivariant Steerable CNN are approximately 1/3 to 1/2 of those of the conventional CNN for both the spin parameter and the inclination angle. In addition, the coefficients of determination of the E(2)-Equivariant Steerable CNN are also closer to 1 than those of the conventional CNN for both the spin parameter and the inclination angle. This indicates that the E(2)-Equivariant Steerable CNN quantitatively shows higher prediction performance than the conventional CNN. Moreover, when the input image is blurred by a Gaussian beam, differences in values of MSEs and ${\rm R}^2$ tend to become larger.

\begin{figure*}[] 
    \centering
        \includegraphics[width=\linewidth]{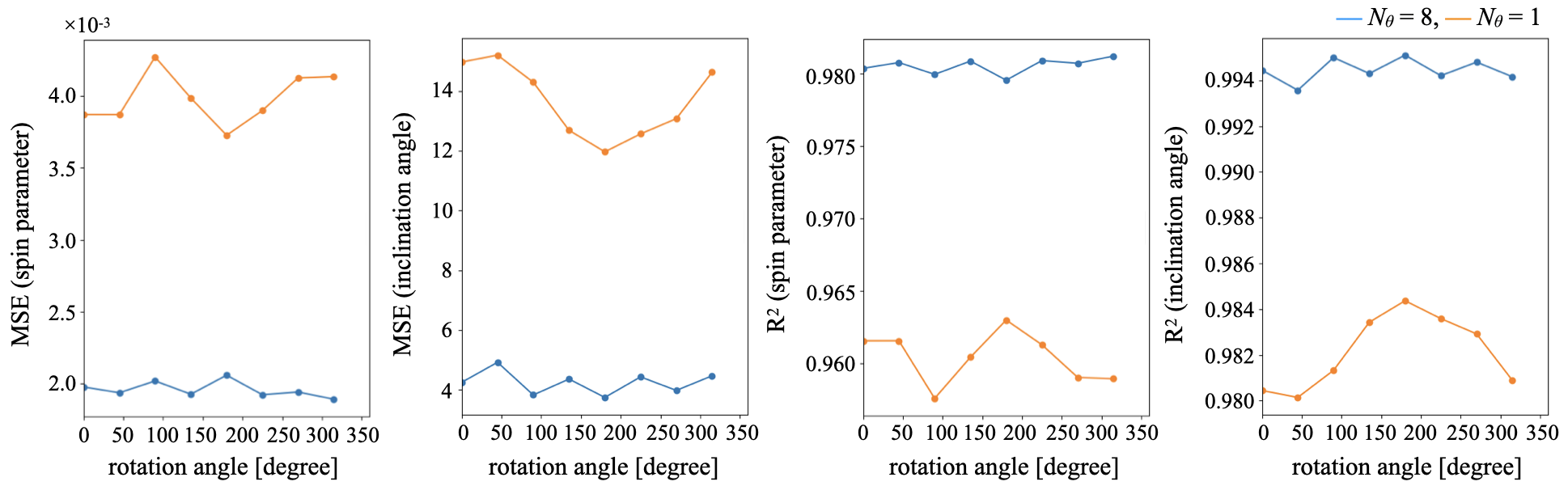}
         \caption{MSE and $\rm R^2$ values for the spin parameter and inclination angle when the input images are rotated by every $45^\circ$. The rotation angle $0^\circ$ corresponds to the case where the angular momentum vector of the BH is in the $+Y$ direction. Blue and orange lines represent the cases of $N_\theta=8$ and $N_\theta=1$, respectively.}
         \label{fig:angle}
\end{figure*}

Furthermore, Figure \ref{fig:angle} shows the values of MSE and $\rm R^2$ for the spin parameter and the inclination angle when the input images in the dataset are rotated by $45^\circ$. We can see that the MSE and $\rm R^2$ in the case of $N_\theta=8$ remain almost unchange when the input images are rotated. However, in the case of $N_\theta=1$, these values change greatly. It can also be said that the E(2)-Equivariant Steerable CNN can extract the equivariant features of the input images.

\subsection{Performance on $n \geq 1$ and $n=0$ subrings}
In order to interpret our results, we investigate the performance of our network on the $n\geq 1$ and $n=0$ subring. Here, we use only the $n\geq 1$ and $n=0$ subrings, which are generated by extracting only $n\geq 1$ and $n=0$ components from the full image, for the training and validation datasets. The network architecture and hyperparameters are the same as in other calculations in this paper.

\begin{figure*}[] 
    \centering
        \includegraphics[width=\linewidth]{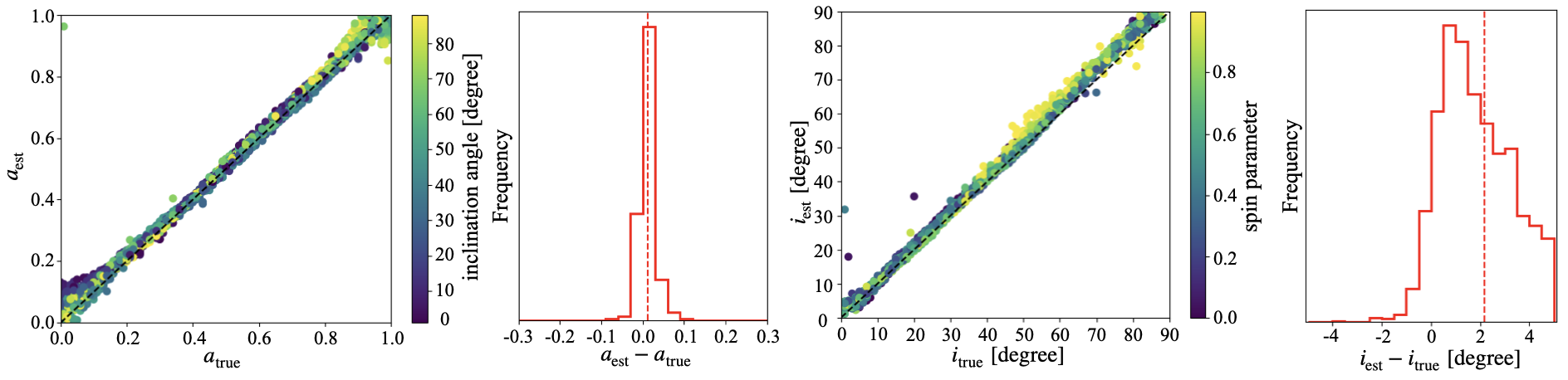}
         \caption{Performance on the images including only the $n\geq 1$ subring. Except for the difference in the dataset, all computational setups are identical to those used in the other calculations in this paper.}
         \label{fig:result_n1}
\end{figure*}

Figure \ref{fig:result_n1} shows the performance on the images including only the $n\geq 1$ subring, and Table \ref{tab:subringtable} shows the quantitative comparison of the models that learn from the full images, only the $n\geq 1$ subring, and only the $n=0$ subring.
\begin{table}
 \begin{center}
 \caption{Quantitative performance comparison of the models that learn from the full images, only the $n\geq 1$ subring, and only the $n=0$ subring.}
 \label{tab:subringtable}
 \begin{tabular}{c|ccc}
  \hline
   & full image & $n\geq 1$ subring & $n=0$ subring \\
   \hline
  MSE (spin parameter) & $1.9\times 10^{-3}$ & $1.0\times 10^{-3}$ & $1.3\times 10^{-3}$\\
  MSE (inclination angle) & $4.2 \rm{\ deg^2}$ & $7.7\rm{\ deg^2}$ & $1.5\rm{\ deg^2}$\\
  ${\rm R^2}$ (spin parameter) & 0.98 & 0.98 & 0.98 \\
  ${\rm R^2}$ (inclination angle) & 0.99 & 0.98 & 0.99 \\
  \hline
 \end{tabular}
 \end{center}
\end{table}
In addition, the MSE and $\rm R^2$ values are $1.0\times 10^{-3}$ and 0.98 for the spin parameter, and $7.7\ {\rm deg^2}$ and 0.98 for the inclination angle, respectively. 

It is implied that the structure of the $n\geq 1$ subring is more important for predicting the spin parameter. Indeed, the MSE for the spin parameter is smaller than that in the fiducial $N_\theta = 8$ case for the original validation data (Section \ref{subsec:comparison} and Table \ref{tab:1_vs_8}), although the value of $\rm R^2$ is the same. This indicates that the performance of the network trained only on the $n\geq 1$ subring is better than that in the fiducial $N_\theta = 8$ case.

\begin{figure*}[] 
    \centering
        \includegraphics[width=\linewidth]{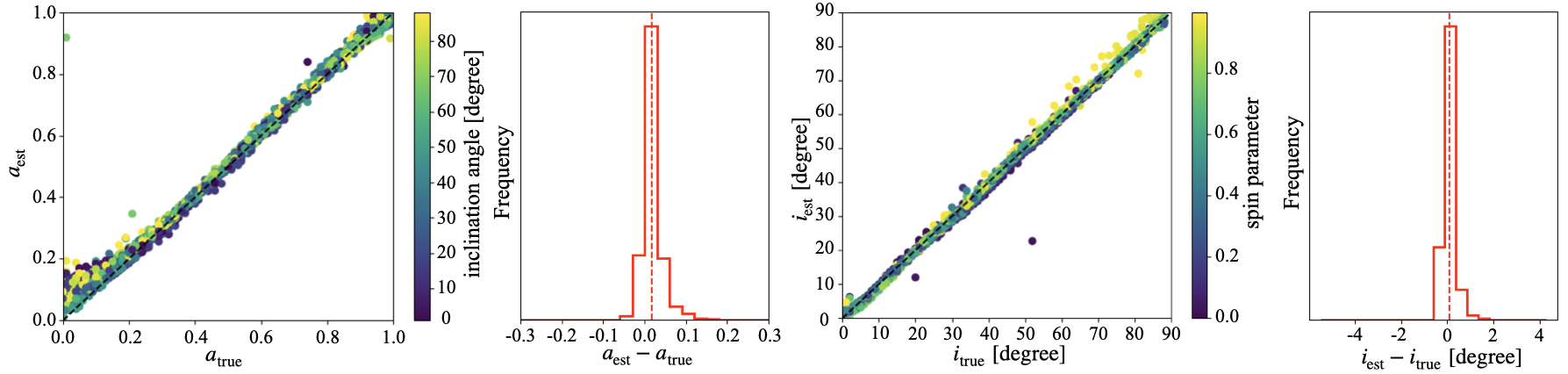}
         \caption{Performance on the images including only the $n=0$ subring. Except for the difference in the dataset, all computational setups are identical to those used in the other calculations in this paper.}
         \label{fig:result_n0}
\end{figure*}

On the other hand, it is also implied that the structure of the $n = 0$ subring (i.e., direct emission from the accretion disk) is more important for predicting the inclination angle. 
Figure \ref{fig:result_n0}  shows the performance on the images including only the $n=0$ subring.
In this case, the MSE and $\rm R^2$ values are $1.3\times 10^{-3}$ and 0.98 for the spin parameter, and $1.5\ {\rm deg^2}$ and 0.99 for the inclination angle, respectively.
As shown in Table \ref{tab:subringtable}, the MSE for the inclination angle obtained in this case is smaller than that obtained by the network trained on the full images.

Previous studies include those whose networks were trained using only $n\geq 1$ subring images and those whose networks were trained using full images. It is important to select an appropriate dataset based on which parameters require high-precision estimation and the costs associated with preparing the dataset.

We note that the spin dependence captured by our network may not originate solely from the ray geometry, such as the shapes and sizes of the photon ring and the lensed horizon. In the equatorial emission model adopted in this work, the BH spin also enters the emission model itself. The emissivity profile in Equation (\ref{eq:logj}) is scaled by the horizon radius $r_+$, which depends on $a$. Therefore, the network may partly rely on the spin dependence of the emission model, in addition to the geometric features of the image. This also applies to the images containing only the $n\geq 1$ subring, because their intensity is weighted by $j(r_n)$ and $g$ as well. Separating these two contributions requires additional calculations.

\subsection{Performance on blurred images} \label{subsec:blurred}
\begin{figure*}[] 
    \centering
        \includegraphics[width=\linewidth]{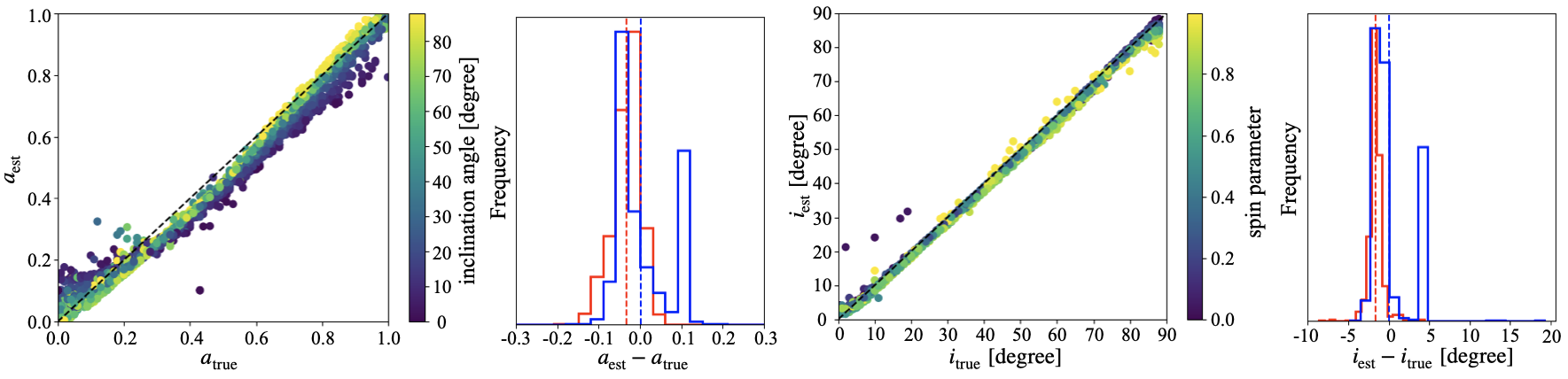}
         \caption{Performance on the images blurred by a $6\ {\rm \mu as}$ Gaussian beam. Each panel is the same as in Figure \ref{fig:result_val}, but the red and blue histograms show the case of $a_{\rm true}\geq 0.5$ and $a_{\rm true}<0.5$.}
         \label{fig:result_6uas}
\end{figure*}

Figure \ref{fig:result_6uas} shows the performance when the input images are blurred by a $6\ {\rm \mu as}$ Gaussian beam motivated by the anticipated angular resolution of BHEX. We note that the trained network is the same as in Section \ref{subsec:validation}, with the only difference being the input images.
The spin parameter can be accurately estimated for the blurred images with a Gaussian beam of $6\ {\rm \mu as}$ in the case of rapidly spinning BHs ($a\gtrsim 0.5$). In the case with $a\gtrsim 0.5$, the standard deviations of the prediction error are approximately 0.03 for the spin parameter, and $0.92^\circ$ for the inclination angle (see red histograms in Figure \ref{fig:result_6uas}). On the other hand, in the case with $a< 0.5$ (see blue histogram in the second panel from the left of Figure \ref{fig:result_6uas}), the predicted spin parameters tend to be slightly larger than the true values, and the standard deviation of the prediction error of the spin parameter is approximately 0.06. This is because, in the case of a smaller spin parameter, the asymmetry of the shape of the $n\geq1$ subring, which is important for estimating the spin parameter, is not prominent. When the spin parameter is large and the inclination angle is nearly $90^\circ$, the asymmetry in the left--right direction of the shape of the $n\geq1$ subring becomes pronounced \citep{Bardeen1973, Teo2003, Takahashi2004}. In addition, because of the frame-dragging effect and the Doppler boosting, the asymmetry of the intensity is also enhanced. In contrast, the shape of the $n\geq1$ subring is almost independent of the spin parameter when the spin parameter is small. We therefore attribute the significant change in the accuracy of the spin parameter prediction around $a\simeq0.5$ to this effect. 

The prediction of the inclination angle shows a trend similar to that of the spin parameter. In the case of both $a\gtrsim 0.5$ (red histogram) and $a< 0.5$ (blue histogram), the range of the prediction error of the inclination angle is almost less than $5^\circ$.

\subsection{Application to images of accretion disks with finite scale height} \label{sec:thickness}
The equatorial emission model assumes that the emissivity is confined to the equatorial plane and is motivated by high-spin images obtained from GRMHD and GRRT simulations.
Therefore, it is expected that the reliability of the equatorial emission model may decrease when the spin parameter is small and the inclination angle is large. In these parameter ranges, the accuracy of the neural network trained on these images may also decrease.

\begin{figure*}[]
    \centering
        \includegraphics[width=\columnwidth]{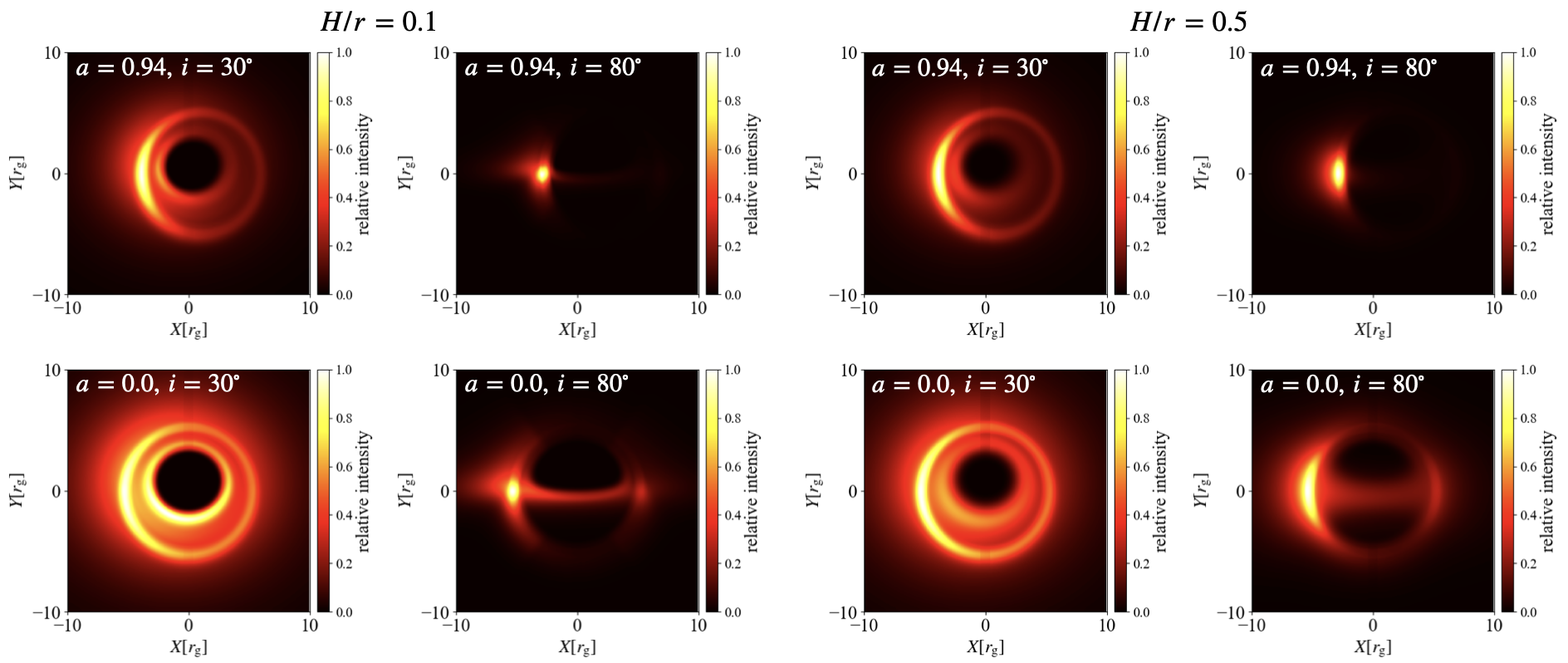}
         \caption{Example blurred images based on the finite scale height model. The top and bottom rows show the images of $a=0.94$ and $0.0$. The first and third columns show the case of $i=30^\circ$, and the second and fourth columns show the case of $80^\circ$. The intensity in this figure is rescaled in the range of $0\leq I(X,Y) \leq1$.}
         \label{fig:semianaRIAF}
\end{figure*}

To test this, we apply our network to images of an accretion disk with a finite scale height and investigate its robustness. For this purpose, we use an emissivity distribution that decays in the direction perpendicular to the equatorial plane.
By applying a Gaussian to the equatorial emissivity shown by Equation (2), the emissivity distribution in the meridional plane $j^\prime (r,z)$ is given by
\begin{align}
    j^\prime (r,z) = \frac{1}{H\sqrt{\pi}} j(r) \exp(-\frac{z^2}{H^2}),
\end{align}
where we define the vertical coordinate associated with the Boyer--Lindquist coordinates ($r, \theta, \phi$) as $z = r\cos\theta$. The equatorial plane corresponds to $\theta=\pi/2$, and $H$ is a typical scale height of the accretion disk. 
We call this model the ``finite scale height model'' in this paper. In this section, we adopt $H/r=0.1, 0.5$. The fluid four velocity is set according to Equations (3) and (4).
Figure \ref{fig:semianaRIAF} shows the example images of the finite scale height model blurred by a 6 $\rm{\mu as}$ Gaussian beam.  
As compared with Figure \ref{fig:example}, we can see that the difference between images based on the finite scale height model and the equatorial emission model is small when the spin parameter is larger and $H/r$ is smaller. 

\begin{figure*}[]
    \centering
        \includegraphics[width=\linewidth]{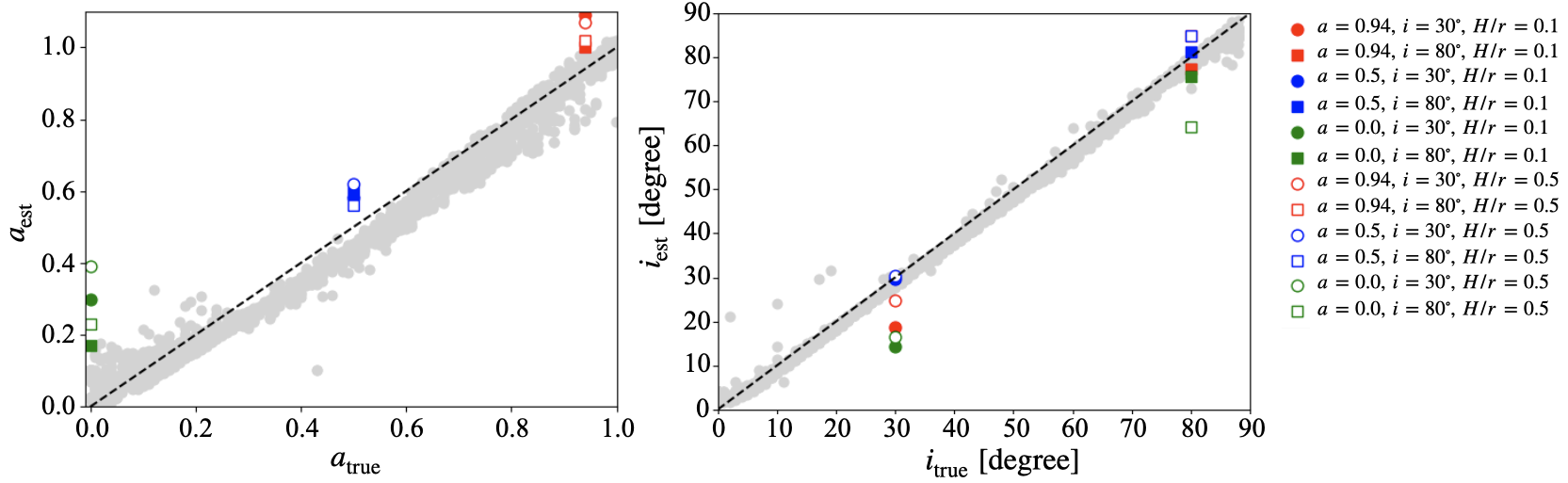}
         \caption{Predictions for the images of the finite scale height model. The red, blue, and green points show the images of $a=0.94, 0.5$, and $0.0$. The circle (square) denotes the case of face-on (edge-on) view, and the filled (empty) points represent the case of $H/r=0.1$ ($H/r=0.5$), respectively. The gray dots are the same as those in the first and third panels from the left in Figure \ref{fig:result_6uas}.}
         \label{fig:result_H}
\end{figure*}

Figure \ref{fig:result_H} shows the performance on the blurred images of the finite scale height model.
Even for the images of the accretion disk with a finite scale height, our network performs reasonably well. The trend that the prediction error increases as the spin parameter decreases is consistent with the results shown in Figure \ref{fig:result_6uas}, which are denoted by gray points in Figure \ref{fig:result_H}. The maximum prediction errors from the true value are about 0.4 for the spin parameter and $20^\circ$ for the inclination angle. 
The dependence on the disk scale height is generally smaller than the dependence on the spin parameter, although noticeable deviations appear particularly for low-spin, high-inclination cases.
It is noteworthy that our network shows reasonably good performance for the spin parameter on the unseen images (images of the finite scale height model) when the spin parameter is high.

\section{Summary} \label{sec:summary}
In this paper, we developed a neural network for predicting the spin parameter and the inclination angle from simulated images. We used simulated images based on the equatorial emission model proposed by \citet{Gralla2020c, Chael2021} as the dataset. We built the network based on the E(2)-Equivariant Steerable CNN to ensure robust outputs for rotated input images, since the orientation of the images (i.e., the direction of the angular momentum vector of the BH projected onto the screen) is generally uncertain. By using the E(2)-Equivariant Steerable CNN, we developed a neural network that can predict the spin parameter and the inclination angle accurately, without manually extracting or selecting image features.

For the validation dataset, the standard deviations of the prediction errors are approximately 0.03 for the spin parameter and $1.62^\circ$ for the inclination angle. By comparing the performance of our E(2)-Equivariant Steerable CNN with that of the conventional CNN, we found that our E(2)-Equivariant Steerable CNN demonstrates quantitatively greater performance than the conventional CNN. Specifically, we compared the mean squared error between the true and predicted values and the coefficient of determination for each model. Both quantitative metrics showed that the E(2)-Equivariant Steerable CNN performs better than the conventional CNN. Furthermore, by investigating the intermediate feature maps after Pooling 2, we demonstrated that the E(2)-Equivariant Steerable CNN can robustly predict the spin parameter and the inclination angle even when the input images are rotated.

To interpret the predictions of our network, we analyzed the saliency maps and trained the network on images containing only the $n\geq 1$, and $n=0$ subring. The network trained only on the $n\geq 1$ ($n=0$) subring yields a smaller MSE for the spin parameter (inclination angle) than the fiducial network. These results imply that the $n\geq 1$ subring is more important for estimating the spin parameter and the $n=0$ subring is more important for estimating the inclination angle.

We also showed that our network predicts the spin parameter and the inclination angle accurately when we input the images blurred with a $6\ \mu {\rm as}$ Gaussian beam corresponding to the expected angular resolution of the BHEX. In particular, the prediction performance is extremely good for rapidly spinning BHs ($a\gtrsim0.5$). In this case, the standard deviations of the prediction errors of the spin parameter and the inclination angle are approximately 0.03 and $0.92^\circ$, respectively. For slowly rotating BHs ($a<0.5$), the standard deviations of the prediction errors are a few times larger than for the rapidly rotating case. When high-resolution observed images become available, the spin parameter and the inclination angle could be quickly estimated using our neural networks.

Furthermore, to investigate the robustness of our neural network, we applied our network to the images of the accretion disk with a finite scale height. As a result, we found that the spin parameter and inclination angle can be estimated with prediction errors smaller than approximately $0.4$ and $20^\circ$, respectively. Our network, which is trained on the images generated under the assumption of the equatorial emission, was found to perform well for images of the accretion disk with a finite scale height, which are not included in the training dataset.
We note that the results shown in Section \ref{sec:thickness} are limited in scope, as they are based on the semi-analytical model. To further improve accuracy, it is necessary to construct a semi-analytical model that incorporates a wider range of spin and emission parameters. While it is expected that estimation accuracy will improve even with a small spin parameter compared to the model presented in this paper. It is also physically anticipated that greater estimation accuracy will be achieved with a larger spin parameter.

Our neural network achieves higher prediction accuracy than the conventional CNN for the same training dataset. These results indicate that rotationally equivariant convolution models are useful for building accurate and robust networks. The capability of the network to handle more realistic simulated images or real observed images will be investigated in future work. By using the realistic images based on GRMHD and GRRT simulations to train the network, it may also become possible to predict important parameters related to the accretion flow, including the mass accretion rate onto the BH and the magnetic field strength near the BH. Furthermore, the comparisons with previous studies conducted in this paper are not fully controlled comparisons due to differences in model structure and datasets. Comparisons with previous models under consistent conditions also remain a future issue. In addition, the spin dependence learned by our network may partly reflect the spin dependence of the emission model through $r_+$, rather than purely the ray geometry. Separating these contributions also remains a future issue.

\begin{acknowledgments}
We thank the anonymous referee for their fruitful comments and helpful suggestions to improve the manuscript. Our numerical simulations were conducted with Cray XC50 and HPE Cray XD2000 at the Center for Computational Astrophysics, National Astronomical Observatory of Japan. This work was supported by the Takahashi Industrial and Economic Research Foundation (MMT), and JSPS KAKENHI Grant numbers 26K17201 (MMT), 23K03445 (YA), 21H04488 (KO), 24K00678 (KO) and 25K01045 (RT, MU, KO, YA, MMT). This work was also supported (in part) by MEXT as ``Program for Promoting Researches on the Supercomputer Fugaku'' (Toward a unified view of the universe: from large scale structures to planets; JPMXP1020200109, Structure and Evolution of the Universe Unraveled by Fusion of Simulation and AI; JPMXP1020230406) (KO), and by the Joint Institute for Computational Fundamental Science (JICFuS, KO) and the Multidisciplinary Cooperative Research Program in CCS, University of Tsukuba.

During the preparation of this manuscript, the authors used ChatGPT (OpenAI) to assist with English translation, language editing, and the development and debugging of computational codes. All AI-assisted outputs were reviewed and validated by the authors, who take full responsibility for the scientific content and results presented in this work.
\end{acknowledgments}

\bibliography{ref}{}
\bibliographystyle{aasjournalv7}



\end{document}